\documentclass[fleqn,usenatbib]{mnras}

\usepackage{newtxtext,newtxmath}

\usepackage[T1]{fontenc}

\DeclareRobustCommand{\VAN}[3]{#2}
\let\VANthebibliography\thebibliography
\def\thebibliography{\DeclareRobustCommand{\VAN}[3]{##3}\VANthebibliography}

\usepackage{graphicx}	
\usepackage[dvipdfmx]{xcolor}
\usepackage{amsmath, bm}	

\title[Phase Transition in the Halo]{Phase Transition Dynamics in The Gaseous Halo I:\\ 
Conditions for Sustaining a Hot Multi-Phase Medium}

\author[I. Seno et al. 2026]{
Izumi Seno,$^{1}$\thanks{E-mail: seno.izumi.y0@nagoya-u.jp}
Shu-ichiro Inutsuka,$^{1}$
and Jiro Shimoda$^{2}$
\\
$^{1}$Department of Physics, Graduate School of Science, Nagoya University, Furo-cho, Chikusa-ku, Nagoya, Aichi 464-8602, Japan\\
$^{2}$Institute for Cosmic Ray Research, The University of Tokyo, 5-1-5 Kashiwanoha, Kashiwa, Chiba 277-8582, Japan
}

\date{Accepted XXX. Received YYY; in original form ZZZ}

\pubyear{\the\year{}}

\begin{document}
\label{firstpage}
\pagerange{\pageref{firstpage}--\pageref{lastpage}}
\maketitle

\begin{abstract}
The formation of the multi-phase structure of the circumgalactic medium is crucial for regulating the net mass accretion rate onto the Galactic disk, which subsequently fuels star formation. 
In this study, we investigate the phase transition dynamics of the gaseous halo by focusing on the non-linear dynamics of thermal instability and determine the conditions for multi-phase structure using two-dimensional hydrodynamic simulations.
We propose a new survival criterion for a multi-phase halo structure. 
In well-known models of bi-stable interstellar medium, multi-phase structure is possible with the limited range of ambient pressure, so-called saturation pressure. 
In contrast, our condition for a multi-phase halo depends on whether the quasi-static temperature intersects the thermal equilibrium curve.
This difference originates from the temperature and density dependence of halo heating, which determines the stability of the high-temperature equilibrium branch and controls the net mass flux across the transition layer.
When high-temperature heating remains efficient, no saturation pressure exists, driving the system into a single-phase hot gas out of thermal equilibrium via complete evaporation of condensed clouds over a long time scale.
Our criterion dictates whether condensed clouds can survive their infall to fuel disk star formation or evaporate to quench gas accretion.
\end{abstract}




\section{Introduction}

Continuous gas accretion from the Galactic gaseous halo is required to sustain ongoing star formation in the Milky Way.
Soft X-ray observations have revealed that the Milky Way is embedded in an extended hot gaseous halo with an estimated total mass of $\simeq 4 \times 10^{10} \, \mathrm{M}_{\odot}$ \citep[e.g.,][]{Miller_Bregman_2013, Miller_Bregman_2015}.
Simultaneously, H\,{\sc i} 21-cm radio surveys show that warm neutral hydrogen (H\,{\sc i}) clouds, often identified as intermediate- and high-velocity clouds (IVCs/HVCs), are widely distributed throughout the halo \citep[e.g.,][]{Wakker+2004, Peek+2007, Putman+2012b, Westmeier_2018}.
However, because distance estimates to these H\,{\sc i} clouds suffer from significant observational uncertainties---even when constrained via absorption-line measurements toward background quasars or halo stars \citep[e.g.,][]{Sembach+1999, Wakker+1999, Richter+2001, Thom+2006, Thom+2008, Wakker+2007, Shull+2009, Lehner_Howk2011, Richter+2017, Fox+2019, Lehner+2022}---their total mass, proper motion, and net mass accretion rates remain highly uncertain.
To overcome these observational limitations, recent theoretical models comparing rotating halo dynamics with H\,{\sc i} kinematics have suggested that ongoing gas accretion in the Milky Way primarily originates from the condensation of hot halo plasma induced by thermal instability \citep{Seno+2026b}.

Thermal instability has been studied extensively since the seminal formulation by \citet{Field1965}.
According to linear perturbation theory, gas undergoes isobaric thermal instability when the effective derivative of pressure with respect to density along the thermal equilibrium curve is negative, i.e., $\partial P / \partial \rho < 0$ \citep[see also][]{Seno+2026a}.
Physically, a positive density perturbation ($\delta \rho > 0$) enhances radiative cooling ($\propto \rho^2$) relative to the surrounding medium.
Consequently, the perturbed denser region loses thermal energy more rapidly, causing its pressure to drop.
This pressure deficit induces further compression by the surrounding gas, amplifying the density contrast and leading to runaway condensation.

Thermal instability is one of the physical mechanisms that locally drives the halo gas out of virial equilibrium.
For the Milky Way, the virial temperature of the halo gas is estimated to be $T_{\rm vir} \sim 10^6\ {\rm K}$, which is consistent with X-ray observations \citep[e.g.,][]{Miller_Bregman_2013, Miller_Bregman_2015}.
Once the halo gas locally cools below $T_{\rm vir}$ via thermal instability, the condensing gas inevitably falls into the gravitational potential well, driving gas accretion that supplies colder gas to the Galactic disk.
Consequently, understanding both the linear \citep{Seno+2026a} and non-linear evolution of thermal instability is crucial.

The phase transition dynamics driven by thermal instability have been extensively studied in the context of the multi-phase structure of the interstellar medium (ISM) \citep[e.g.,][]{Koyama_Inutsuka2002, Koyama_Inutsuka2006, Iwasaki_Inutsuka2014}, which comprises cold molecular gas at $T \sim 10^2\ {\rm K}$ and H\,{\sc i} clouds at $T \sim 10^4\ {\rm K}$. 
\citet{Zeldovich_Pikelner_1969} demonstrated the existence of a unique two-phase equilibrium pressure, known as the saturation pressure $P_{\rm sat}$.
At this pressure, the net conductive heat flux across the phase interface vanishes, establishing a static equilibrium with zero net mass flux.
Although it was originally argued that pressure relaxation toward $P_{\rm sat}$ operates on a timescale excessively longer than the thermal conduction timescale, subsequent studies have revised this picture.

Specifically, \citet{Koyama_Inutsuka2006} revealed via non-linear hydrodynamic simulations that local pressure relaxation is primarily governed by the much shorter radiative cooling timescale of the H\,{\sc i} gas, allowing the system to rapidly approach the saturation state. 
Furthermore, multi-dimensional studies \citep[e.g.,][]{Iwasaki_Inutsuka2014} have shown that the local saturation pressure depends sensitively on the curvature and geometry of the phase interface \citep{Graham_Langer1973, Nagashima+2005}. 
This geometric dependence prevents the system from settling into a single, uniform static pressure. Instead, spatial variations in curvature perpetuate continuous phase transitions, driving self-sustained two-phase turbulence within the ISM and molecular clouds. 
Consequently, the non-linear behavior of thermal instability in the Galactic disk ISM is now well established.


Despite this extensive progress in ISM physics, the phase transition dynamics in the Galactic halo remain poorly understood due to the vastly different environment and the distinct microphysics governing cooling, heating, and thermal conduction. 
Specifically, whether clouds that are colder and denser than the ambient hot gas can survive in the halo is a crucial factor in determining the net mass accretion rate onto the Galactic disk \citep[e.g.,][]{Shimoda+2024}. 
While several numerical studies have investigated cloud survival in such environments \citep[e.g.,][]{Gronke_Oh_2018, Gronke_Oh_2020, Li+2020, FaucherGiguere_Oh_2023, Richie_Schneider_2024, Gronke_Schneider_2026}, these calculations typically adopt pre-existing clouds as the initial conditions. 
Consequently, the dynamical formation and fate of multi-phase structures formed via thermal instability remain unclear.

Motivated by this, we investigate the phase transition dynamics in the Galactic halo, beginning from the formation stage of these colder and denser clouds, by conducting two-dimensional (2D) high-resolution hydrodynamic simulations \citep[see also][]{Koyama_Inutsuka2006, Iwasaki_Inutsuka2014}. 
Based on a physical model incorporating radiative cooling, thermal conduction, and parametrized heating, we analytically derive a quasi-static temperature criterion that governs this non-linear evolution. 
We then use our simulations to systematically clarify how the temperature and density dependence of the heating processes determines the resulting multi-phase structure.

This paper is organized as follows.
Section~\ref{sec:model} describes the governing physical equations, the parametrized heating models, and the numerical setup.
Section~\ref{sec:static} derives the analytical criterion for the static state.
Section~\ref{sec:results} presents the dynamical evolution, thermodynamic trajectories, and phase mass fractions from our simulations, and discusses the resulting phase transition dynamics.
Section~\ref{sec:discuss:survival} explores the astrophysical implications for multi-phase structure in the Galactic halo.
Finally, Section~\ref{sec:conclusion} summarizes our conclusions.

\section{Model}
\label{sec:model}

In this section, we describe our hydrodynamic model and numerical setup.

\subsection{Basic Equations}
\label{subsec:equations}

We solve the equations of hydrodynamics incorporating radiative cooling, volumetric heating, and thermal conduction, which are written as follows:
\begin{align}
	&\dfrac{\partial \rho}{\partial t} + \dfrac{\partial}{\partial x^i} (\rho v^i) = 0,
	\label{eq:EoC}\\
	&\dfrac{\partial}{\partial t} (\rho v^i) + \dfrac{\partial}{\partial x^j} (\rho v^i v^j + P \delta^{ij}) =  0,
	\label{eq:EoM}\displaybreak\\
	&\dfrac{\partial E}{\partial t} + \dfrac{\partial}{\partial x^i} \left [ v^i \left ( E + P \right ) - \kappa (T) \dfrac{\partial T}{\partial x^i} \right ] = -\left ( \dfrac{\rho}{\bar{m}} \right )^2 \Lambda (T) + \mathcal{G}(\rho/\bar{m}, T),
	\label{eq:Energy}\\
	& P = (\gamma - 1)e = \dfrac{\rho}{\bar{m}} k_{\rm B} T,
	\label{eq:EoS}
\end{align}
Here, $\bm{v}$ is the velocity vector, while $\rho$, $P$, and $T$ are the gas mass density, pressure, and temperature, respectively. 
$E = \rho v^2 / 2 + e$ is the total energy density, where $e = P / (\gamma - 1)$ is the internal energy density and $\gamma = 5/3$ is the adiabatic index (or the ratio of specific heats).
$k_{\rm B} = 1.38\times 10^{-16}\ {\rm erg\ K^{-1}}$ is the Boltzmann constant, and $\bar{m} \simeq 9.97 \times 10^{-25}\ {\rm g}$ is the mean particle mass, assumed to be constant corresponding to a fully ionized plasma with solar abundances ($\mu \simeq 0.6$). 
In Equation~\eqref{eq:Energy}, $\Lambda (T)$ and $\mathcal{G} (\rho / \bar{m}, T)$ represent the radiative cooling function and the volumetric heating rate, respectively, while $\kappa(T)$ is the thermal conductivity. These physical terms and parameter prescriptions are detailed in the following subsections.

\subsection{Radiative Cooling and Thermal Conduction}
\label{subsec:cooling_conduction}

\begin{figure}
	\centering
	\includegraphics[width=0.95\linewidth]{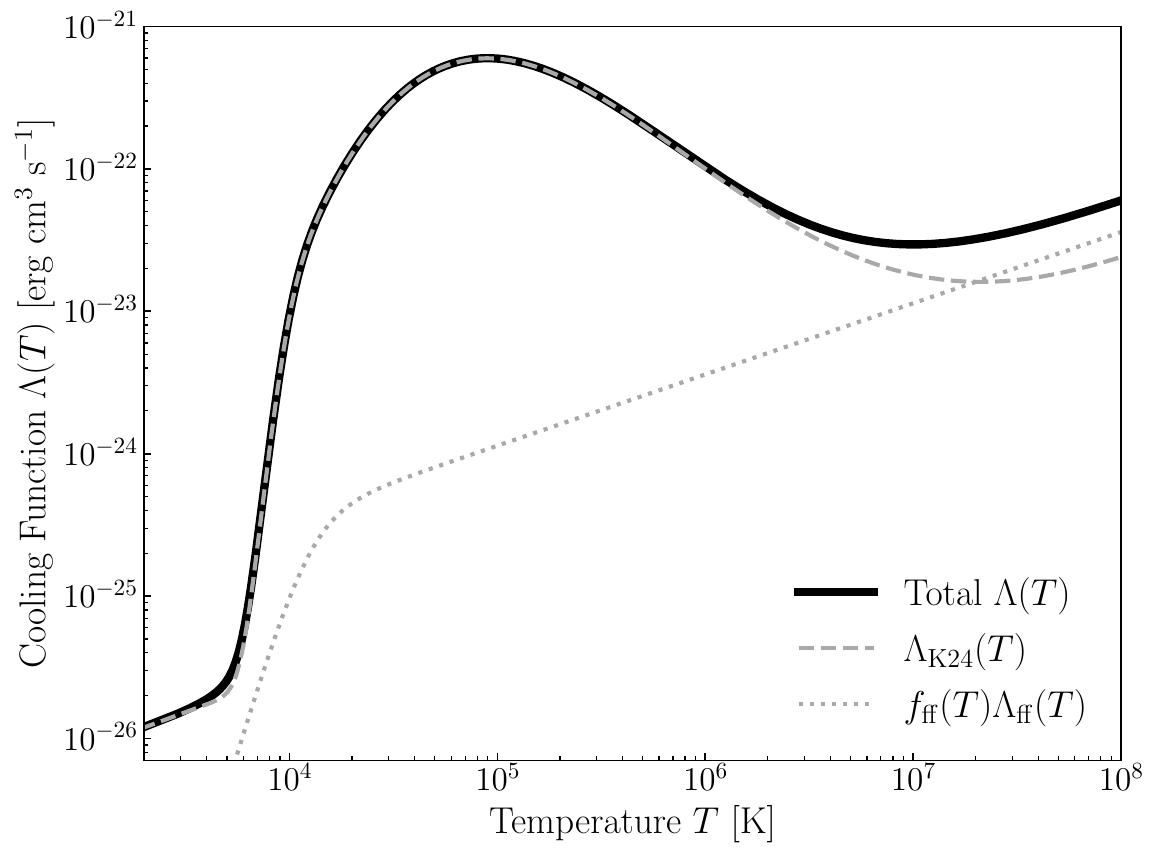}
	\caption{Temperature profile of the cooling function used in this paper. The black solid curve represents the total cooling function $\Lambda(T)$. The grey dashed curve shows the cooling function proposed by \citet{Kakiuchi+2024}, $\Lambda_{\rm K24}(T)$, and the grey dotted curve shows the thermal bremsstrahlung component $\Lambda_{\rm ff}(T)$ multiplied by the cutoff function $f_{\rm ff}(T)$.}
	\label{fig:cooling_function}
\end{figure}

We adopt an analytic radiative cooling function $\Lambda(T)$ assuming solar abundances under collisional ionization equilibrium (CIE; \citealp{Sutherland_Dopita1993}). 
In standard CIE calculations, radiative cooling consists of bound--bound transitions (permitted, intersystem, and forbidden lines, as well as two-photon decay), free--free emission (thermal bremsstrahlung), and free--bound emission (recombination continuum).
To model these processes across a wide temperature range ($10^2\ {\rm K} \le T \lesssim 10^8\ {\rm K}$), we express the total cooling function as:
\begin{align}
	\Lambda (T) = \Lambda_{\rm K24}(T) + f_{\rm ff}(T) \Lambda_{\rm ff} (T).
	\label{eq:CF}
\end{align}
Here, $\Lambda_{\rm K24}(T)$ is the analytic fitting formula proposed by \citet{Kakiuchi+2024}, which connects the low-temperature interstellar cooling curve of \citet{Koyama_Inutsuka2002} with the CIE cooling curve of \citet{Sutherland_Dopita1993} for $10^2\ {\rm K} \le T \le 10^7\ {\rm K}$ (see Appendix~A of \citealt{Kakiuchi+2024}). 
Although \citet{Sutherland_Dopita1993} cover temperatures up to $10^{8.5}\ {\rm K}$, $\Lambda_{\rm K24}(T)$ is fitted only up to $T \le 10^7\ {\rm K}$.
We therefore supplement it with the thermal bremsstrahlung rate $\Lambda_{\rm ff}(T) = 3.27 \times 10^{-27}\ {\rm erg\ s^{-1}\ cm^3}\ (T / 1\ {\rm K})^{1/2}$ \citep{Sarazin1988} to ensure the $\propto T^{1/2}$ asymptote at $T \ge 10^7\ {\rm K}$, using the cutoff function $f_{\rm ff}(T) = 0.5 [1 + \tanh \{ 5 \log (T / 10^4\ {\rm K}) \}]$ below $10^4\ {\rm K}$. 
Any overlap in bremsstrahlung at $10^4\text{--}10^7\ {\rm K}$ is negligible, as metal-line cooling dominates ($\Lambda_{\rm K24} \gg \Lambda_{\rm ff}$). 
Figure~\ref{fig:cooling_function} shows the resulting cooling function $\Lambda(T)$ and its individual components.

Thermal conduction is necessary to properly resolve thermal instability at small scales, and we therefore include it in our simulations.
In this study, we adopt a model that smoothly connects the thermal conductivity coefficient of neutral gas ($\kappa_{\rm n}$; \citealp{Parker1953}) with that of a fully ionized plasma ($\kappa_{\rm i}$; \citealp{Spitzer2006}):
\begin{align}
	\kappa(T) = \frac{1-f_{\rm cond}(T)}{2} \kappa_{\rm n}(T) +  \frac{1+f_{\rm cond}(T)}{2} \kappa_{\rm i} (T).
    \label{eq:Model_conduction}
\end{align}
Here, $\kappa_{\rm n} (T) = 2.5 \times 10^3\ {\rm erg~s^{-1}~cm^{-1}~K^{-1}} (T / 1\ {\rm K})^{1/2}$ is the thermal conductivity for neutral gas \citep{Parker1953}, while $\kappa_{\rm i} (T) = 1.2 \times 10^{-6}\ {\rm erg~s^{-1}~cm^{-1}~K^{-1}} (T / 1\ {\rm K})^{5/2}$ is that for a fully ionized plasma \citep{Spitzer2006}.
To smoothly interpolate between $\kappa_{\rm n}(T)$ and $\kappa_{\rm i}(T)$, we introduce the switching function $f_{\rm cond}(T) = \tanh [ 10\log (T / T_{\rm trans}) ]$, where $T_{\rm trans} \simeq 4.0 \times 10^{4}\ {\rm K}$ is the transition temperature at which $\kappa_{\rm n}(T_{\rm trans}) = \kappa_{\rm i}(T_{\rm trans})$. 

\subsection{Volumetric Heating Models}
\label{subsec:heating}

\begin{table*}
\caption{Parametrized heating rate models and their corresponding physical characteristics. The volumetric heating rate is modeled as $\mathcal{G} = \mathcal{G}(\rho / \bar{m}, T)$. The coefficient $\mathcal{G}_0$ is fixed such that the thermal equilibrium curve $\mathcal{G}(\rho/\bar{m}, T) = (\rho/\bar{m})^2 \Lambda(T)$ passes through $(\rho_{\rm fix}/\bar{m}, T_{\rm fix}) = (10^{-2}\ {\rm cm^{-3}}, 10^5\ {\rm K})$.}
\label{tab:Heating_parameters}
\centering
\begin{tabular}{ccc}
\hline
\hline
Model &	$\mathcal{G}(\rho/\bar{m}, T)$ & Physical characteristics \\
\hline
1 & $(\rho / \bar{m}) \mathcal{G}_0$ & Photoelectric heating model in the typical ISM (constant rate per unit mass) \\[3mm]
2 & $(\rho / \bar{m}) \mathcal{G}_0 \exp (-\frac{T}{2 \times 10^5\ {\rm K}})$ & Photoelectric heating model with high-temperature cutoff due to ionization \\[3mm]
3 & $(\rho / \bar{m})^{-0.5} \mathcal{G}_0$  & CR heating model via Alfv\'en wave dissipation\\
\hline
\end{tabular}
\end{table*}

One of the main difficulties in modeling the Galactic halo is the profound uncertainty regarding the dominant volumetric heating mechanism. 
In the typical ISM, photoelectric heating dominates, whereas in the diffuse Galactic halo, cosmic-ray heating via Coulomb collisions \citep{Fransson_Chevalier1985} and Alfv\'{e}n wave dissipation \citep{Thomas_Pfrommer2019, Shimoda_Inutsuka2022} has been proposed as a primary mechanism. 
Since different heating mechanisms depend differently on the local gas density and temperature, they directly alter the thermal equilibrium state.

Therefore, we treat the volumetric heating rate $\mathcal{G}$ as a free parameter, modeling its dependence on the number density $\rho/\bar{m}$ and temperature $T$ as $\mathcal{G} = \mathcal{G}(\rho/\bar{m}, T)$. 
By systematically varying the functional form of the heating rate, we can investigate the impact of the heating prescription on the development of thermal instability. 
Here, the normalization coefficient $\mathcal{G}_0$, which is independent of $\rho / \bar{m}$ and $T$, is chosen such that the thermal equilibrium curve, defined by $\mathcal{G}(\rho/\bar{m}, T) = (\rho/\bar{m})^2 \Lambda(T)$, passes through a fixed reference point $(\rho_{\rm fix}/\bar{m}, T_{\rm fix}) = (10^{-2}\ {\rm cm^{-3}}, 10^5\ {\rm K})$ on the phase diagram. 
At this reference point, the thermal pressure is $P_{\rm fix} / k_{\rm B} = (\rho_{\rm fix}/\bar{m}) T_{\rm fix} = 10^3\ {\rm K\ cm^{-3}}$, which is less than or comparable to the typical ISM pressure.

Table~\ref{tab:Heating_parameters} summarizes the volumetric heating rate models explored in this study, along with their corresponding physical characteristics:
\begin{itemize}
	\item \textbf{Model 1} $\mathcal{G} \propto (\rho / \bar{m})$: Represents a constant heating rate per unit mass ($\mathcal{G} \propto \rho$), mimicking the photoelectric heating commonly adopted in ISM studies \citep[e.g.,][]{Koyama_Inutsuka2004, Koyama_Inutsuka2006, Iwasaki_Inutsuka2014}. Here, the normalization $\mathcal{G}_0 \sim 10^{-23}\ {\rm erg~s^{-1}}$ is chosen to be substantially larger than the typical solar neighbourhood value ($\simeq 2 \times 10^{-26}\ {\rm erg~s^{-1}}$) in order to balance cooling in the halo environment \citep[e.g.,][]{McCourt+2012, Sharma+2012}.
	\item \textbf{Model 2} $\mathcal{G} \propto (\rho / \bar{m}) \exp (-T / 2 \times 10^5\ {\rm K})$: Represents a volumetric heating rate with a temperature-dependent normalization factor, capturing the decrease in heating efficiency per unit mass at high temperatures caused by the elevated ionization fraction \citep[e.g.,][]{Cen1992, Draine2010, Kakiuchi+2024}. 
	\item \textbf{Model 3} $\mathcal{G} \propto (\rho / \bar{m})^{-0.5}$: Represents a volumetric heating rate with a $\rho^{-0.5}$ dependence ($\mathcal{G} \propto \rho^{-0.5}$), mimicking cosmic-ray heating. In this scenario, streaming cosmic rays transfer momentum and energy to the thermal gas via Alfv\'{e}n wave dissipation, heating lower-density plasma more efficiently per particle \citep[e.g.,][]{Kulsrud2005, Thomas_Pfrommer2019, Shimoda_Inutsuka2022}.
\end{itemize}
Note that these models do not strictly describe the exact microphysics of specific heating mechanisms; rather, they serve as phenomenological prescriptions that capture characteristic trends with density and temperature.

\subsection{Numerical Setup and Resolution Requirement}
\label{subsec:setup}

We perform two-dimensional (2D) hydrodynamic simulations using the Athena++ code \citep{Stone+2020}. To accurately resolve contact discontinuities between the hot and warm phases, we employ the HLLC Riemann solver. The source terms governing radiative cooling, volumetric heating, and thermal conduction in Equation~\eqref{eq:Energy} are integrated using an explicit time-stepping scheme.
We consider a square computational domain of $-20\ {\rm pc} \le x, y \le 20\ {\rm pc}$ ($L_x = L_y = 40\ {\rm pc}$), with periodic boundary conditions imposed along both the $x$- and $y$-directions.

To correctly capture the non-linear evolution of thermal instability and avoid artificial numerical suppression, the spatial grid resolution $\Delta x$ must resolve the Field length ($\lambda_{\rm F}$; e.g., \citealp{Koyama_Inutsuka2004}). The Field length characterizes the scale where thermal conduction balances radiative cooling, defined by $\lambda_{\rm F} \simeq \sqrt{\kappa (T) T / (\rho / \bar{m})^2 \Lambda(T)}$ \citep[e.g.,][]{Field1965, Seno+2026a}. Around $T \sim 10^5\ {\rm K}$, the Field length is estimated as:
\begin{align}
	\begin{aligned}
	\lambda_{\rm F} \simeq 6.5 \times 10^{-1}~{\rm pc}\ 
	&\left ( \dfrac{\rho}{10^{-26}\ {\rm g\ cm^{-3}}}\right )^{-1} \left ( \dfrac{T}{10^5\ {\rm K}}\right )^{7/4} \\
	& \times \left ( \dfrac{\Lambda}{10^{-21}\ {\rm erg~s^{-1}~cm^3}}\right )^{-1/2}.
	\end{aligned}
	\label{eq:Field_length}
\end{align}
We satisfy this Field criterion across all models by discretizing the domain with a uniform grid of $N = 512^2$ cells, corresponding to a spatial resolution of $\Delta x = \Delta y \simeq 7.8 \times 10^{-2}\ {\rm pc}$ ($< \lambda_{\rm F}$). 
The physical impacts of grid resolution and the behavior when the Field criterion is violated are investigated in Appendix~\ref{sec:appendix_resolution}.

\subsection{Initial Conditions}
\label{subsec:IC}

To self-consistently solve the phase transition dynamics triggered by thermal instability, we set the initial conditions of our simulations using a thermal equilibrium state superimposed with spatial density perturbations.

For a given initial temperature $T_{\rm ini}$, the corresponding initial gas density $\rho_{\rm ini}$ is uniquely determined by the condition of initial thermal balance for each heating model:
\begin{align}
    \mathcal{G}(\rho_{\rm ini}/\bar{m}, T_{\rm ini}) = \left ( \dfrac{ \rho_{\rm ini} }{ \bar{m} } \right )^2 \Lambda(T_{\rm ini}).
    \label{eq:Initial_density}
\end{align}
In this study, we examine two cases: $T_{\rm ini} = 10^5\ {\rm K}$ and $2\times10^5\ {\rm K}$.

In addition to the heating models, the choice of the initial temperature ($T_{\rm ini}$) serves as a key parameter to explore how the evolutionary trajectories depend on the starting state on the phase diagram. 
Although these $T_{\rm ini}$ values are lower than the typical temperature of the Galactic halo ($\sim 10^6\ {\rm K}$), this setup effectively yields two distinct phases at $T \sim 10^4\ {\rm K}$ and $T \sim 10^6\ {\rm K}$ along the equilibrium curve during temporal evolution. 
From a numerical perspective, selecting these lower $T_{\rm ini}$ values enables us to resolve the extremely short Field length (Equation~\ref{eq:Field_length}) of the denser and colder components formed through thermal condensation without employing computationally expensive adaptive mesh refinement.

\begin{figure}
	\centering
	\includegraphics[width=0.95\linewidth]{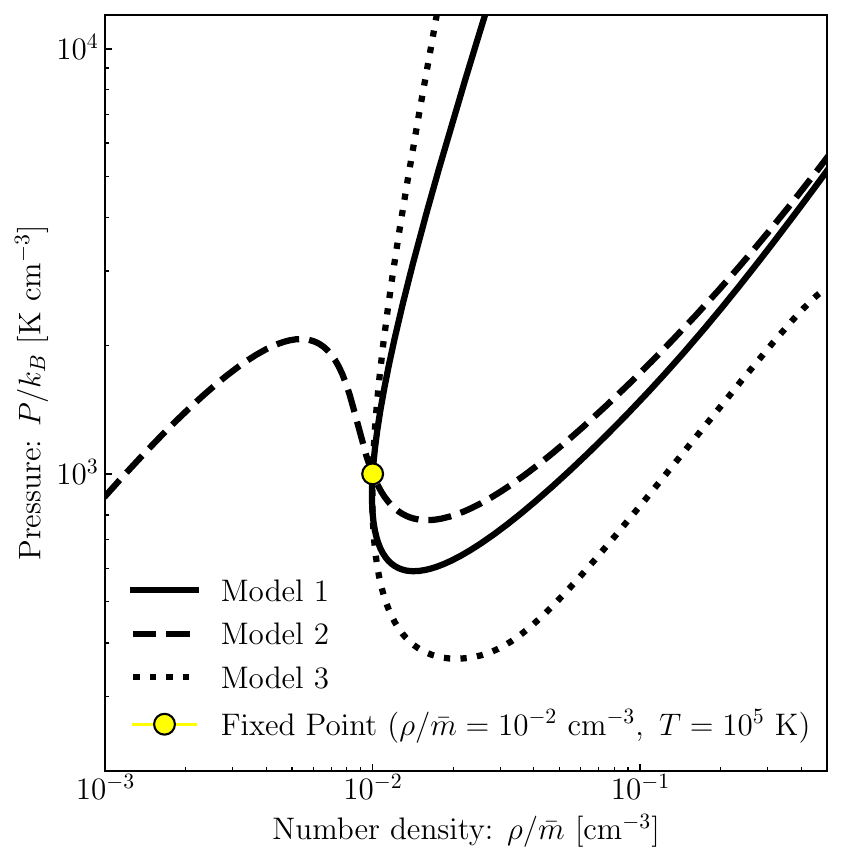}
	\caption{Thermal equilibrium curves $\mathcal{G}(\rho/\bar{m}, T) = (\rho/\bar{m})^2 \Lambda(T)$ for each model on the $(\rho / \bar{m})$--$P$ phase diagram, where $k_{\rm B}$ is the Boltzmann constant. The curves represent the different heating models listed in Table~\ref{tab:Heating_parameters}, while the circled symbol marks the fixed reference point $(\rho_{\rm fix}/\bar{m}, T_{\rm fix}) = (10^{-2}\ {\rm cm^{-3}}, 10^5\ {\rm K})$.}
	\label{fig:EQcurve_models}
\end{figure}

Figure~\ref{fig:EQcurve_models} shows the thermal equilibrium curves for each model on the ($\rho/\bar{m}$)-$P$ phase diagram, focusing on the reference point $T_{\rm ini} = 10^5\ {\rm K}$. When the heating rate decreases with increasing temperature (Model~2), the equilibrium curve exhibits a ``bi-stable'' phase structure, where two distinct branches exhibit a positive slope ($dP/d\rho > 0$) in both the lower- and higher-density regimes. 
This resembles the typical ISM, where the gas phase with $T > T_{\rm ini}$ and $\rho < \rho_{\rm ini}$ is thermally stable. 
In contrast, Models~1 and 3 are strictly ``mono-stable'', in which the higher-temperature branch (equivalently $\rho < \rho_{\rm ini}$) is modified to pass through the $\rho > \rho_{\rm ini}$ region.

Whether the system possesses a bi-stable or mono-stable structure, as well as the specific temperature range in which these branches appear, fundamentally depends on the profound uncertainty in the volumetric heating rate prescriptions. In this context, our choice of $T_{\rm ini} = 10^5\ {\rm K}$ and $2\times10^5\ {\rm K}$ serves as a robust parameter selection. 
This specific setup allows us to adequately resolve the spatial scale of thermal condensation while systematically investigating how the presence of stable and unstable branches dictates the resulting phase transition dynamics.

The computational domain is initially filled with this uniform equilibrium gas at $(\rho_{\rm ini}, T_{\rm ini})$ with a stationary velocity field ($\bm{v}=0$). 
To initiate the growth of thermal instability, random density perturbations with a flat spatial power spectrum and a minimum wavelength of $5\ {\rm pc}$ are superimposed onto the initial uniform state \citep{Iwasaki_Inutsuka2014}. The fractional density fluctuation amplitude is $\delta\rho/\rho = 0.1$ \citep{McCourt+2012, Sharma+2012}.

\section{Analytical Criterion for the Static State}
\label{sec:static}

Before presenting our numerical simulation results, we establish the analytical foundation for a novel temperature criterion governing phase equilibrium, which is determined by the overall balance among radiative cooling, volumetric heating, and thermal conduction. 
This criterion serves as a crucial theoretical benchmark for physically interpreting the non-linear evolution and phase transition dynamics presented in Section~\ref{sec:results}.

To understand the conditions governing the phase transition, we consider a steady-state solution in one-dimensional (1D) plane-parallel geometry, following \citet{Zeldovich_Pikelner_1969}. 
Since the phase transition and cloud evolution driven by thermal instability typically occur in the subsonic, low-Mach-number regime, we employ the isobaric approximation, assuming a uniform ambient pressure across the system ($P = {\rm const.}$). 
Under this isobaric assumption, and by neglecting the gas kinetic energy relative to the thermal energy, the conservation of energy in steady state reduces to a simple form. 
By defining the constant mass flux as $j \equiv \rho v$, we can write the energy flux equation as
\begin{align}
\dfrac{\gamma}{\gamma - 1} \dfrac{k_{\rm B}}{\bar{m}} j\dfrac{dT}{dx} - \dfrac{d}{d x} \left( \kappa \dfrac{d T}{d x} \right)
= -\left(\frac{\rho}{\bar{m}}\right)^2 \Lambda(T) + \mathcal{G}.
\label{eq:static:energy_flux}
\end{align}
This equation represents the balance among thermal conduction, advection, and radiative cooling/heating.
Integrating Equation~\eqref{eq:static:energy_flux} spatially from $x = -\infty$ to $\infty$ under the boundary conditions of spatially uniform temperature at both boundaries ($dT/dx \to 0$ as $x \to \pm \infty$), we obtain the following relationship:
\begin{align}
C_P j (T_{\rm high} - T_{\rm low})
= -\int_{-\infty}^{\infty}dx\  \left[ \left(\frac{\rho}{\bar{m}}\right)^2 \Lambda(T) - \mathcal{G} \right],
\label{eq:static:energy_integ}
\end{align}
where $C_P = \gamma k_{\rm B} / (\gamma - 1) \bar{m}$ is the specific heat capacity at constant pressure.
Here, we assume that the colder gas ($T_{\rm low}$) is located at $x < 0$ and the hotter gas ($T_{\rm high}$) at $x > 0$, so that a positive mass flux ($j > 0$) corresponds to evaporation from the colder phase to the hotter phase.

However, directly evaluating the spatial integral on the right-hand side of Equation~\eqref{eq:static:energy_integ} requires knowledge of the detailed spatial profiles $T(x)$ and $\rho(x)$ within the transition layer, making it impractical as a criterion for the phase transition. 
Therefore, by multiplying both sides of Equation~\eqref{eq:static:energy_flux} by $\kappa(T)(dT/dx)$ (an integrating factor for the thermal conduction term) and integrating spatially, we obtain a more practical formulation that eliminates the explicit dependence on the spatial coordinate $x$:
\begin{align}
	C_P j \int_{-\infty}^{\infty} dx\ \kappa\left(  \dfrac{dT}{dx} \right)^2
	=-\int_{T_{\rm low}}^{T_{\rm high}}dT\  \kappa \left[ \left(\frac{\rho}{\bar{m}}\right)^2 \Lambda(T) - \mathcal{G} \right].
	\label{eq:static:energy_integ_T}
\end{align}
Under the static condition ($j=0$), Equation~\eqref{eq:static:energy_integ_T} reduces to
\begin{align}
\int_{T_{\rm low}}^{T_{\rm high}}dT\  \kappa \left[ \left(\frac{\rho}{\bar{m}}\right)^2 \Lambda(T) - \mathcal{G} \right] = 0.
\label{eq:static:static}
\end{align}
This equation represents the overall energy balance among cooling, heating, and thermal conduction across the entire system in the absence of advection.

\citet{Zeldovich_Pikelner_1969} showed that the static condition in Equation~\eqref{eq:static:static} can be satisfied only when $P = P_{\rm sat}$ ($P_{\rm sat}$ denotes the saturation pressure), assuming that both the colder ($T_{\rm low}$) and hotter ($T_{\rm high}$) phases are thermally stable and in thermal equilibrium.
However, our generalized framework allows us to define a corresponding quasi-static hotter gas temperature, $T_{\rm stat}$, for any arbitrary, given ambient pressure $P$. 
By setting $j = 0$ and keeping $P$ constant, Equation~\eqref{eq:static:energy_integ_T} determines $T_{\rm stat}$ as the upper integration limit that satisfies the following phase equilibrium condition:
\begin{align}
	\int_{T_{\rm low}}^{T_{\rm stat}}dT\  \kappa (T) \left[ \left(\frac{\rho}{\bar{m}}\right)^2 \Lambda(T) - \mathcal{G} \right] = 0.
	\label{eq:static:static_T_stat}
\end{align}
Here, for a chosen constant ambient pressure $P$, the stable colder phase temperature $T_{\rm low}$ is uniquely determined from the thermal equilibrium curve, and the gas density inside the integrand is evaluated as $\rho(T) / \bar{m} = P / k_{\rm B}T$.

From this analytical relation, whether a multi-phase structure can be sustained is expected to depend on whether $T_{\rm stat}$ intersects the thermal equilibrium curve to yield a saturation pressure $P_{\rm sat}$.
If $T_{\rm stat}$ does not intersect the equilibrium curve, no $P_{\rm sat}$ exists; the system would lack a static two-phase equilibrium and evolve toward a single-phase hot gas as colder clouds evaporate.
Conversely, if $T_{\rm stat}$ intersects a thermally stable higher-temperature branch at $P_{\rm sat}$, the system is expected to relax toward $P_{\rm sat}$ and sustain a multi-phase structure.

Note that while the classical framework \citep{Zeldovich_Pikelner_1969} restricts the static condition only to a specific single pressure ($P = P_{\rm sat}$), our generalized framework extends this concept to any arbitrary ambient pressure. This extension is physically vital because the hot ambient gas in the Galactic halo does not generally stay at $P_{\rm sat}$. 
By shifting the focus from a unique “saturation pressure” to a continuous ``quasi-static temperature $T_{\rm stat}$'', we can systematically predict whether dynamically formed clouds undergo complete evaporation or maintain a multi-phase structure, as demonstrated in Section~\ref{sec:results}.


\section{Numerical Result and Interpretation}
\label{sec:results}

\begin{figure*}
\includegraphics[width=\linewidth]{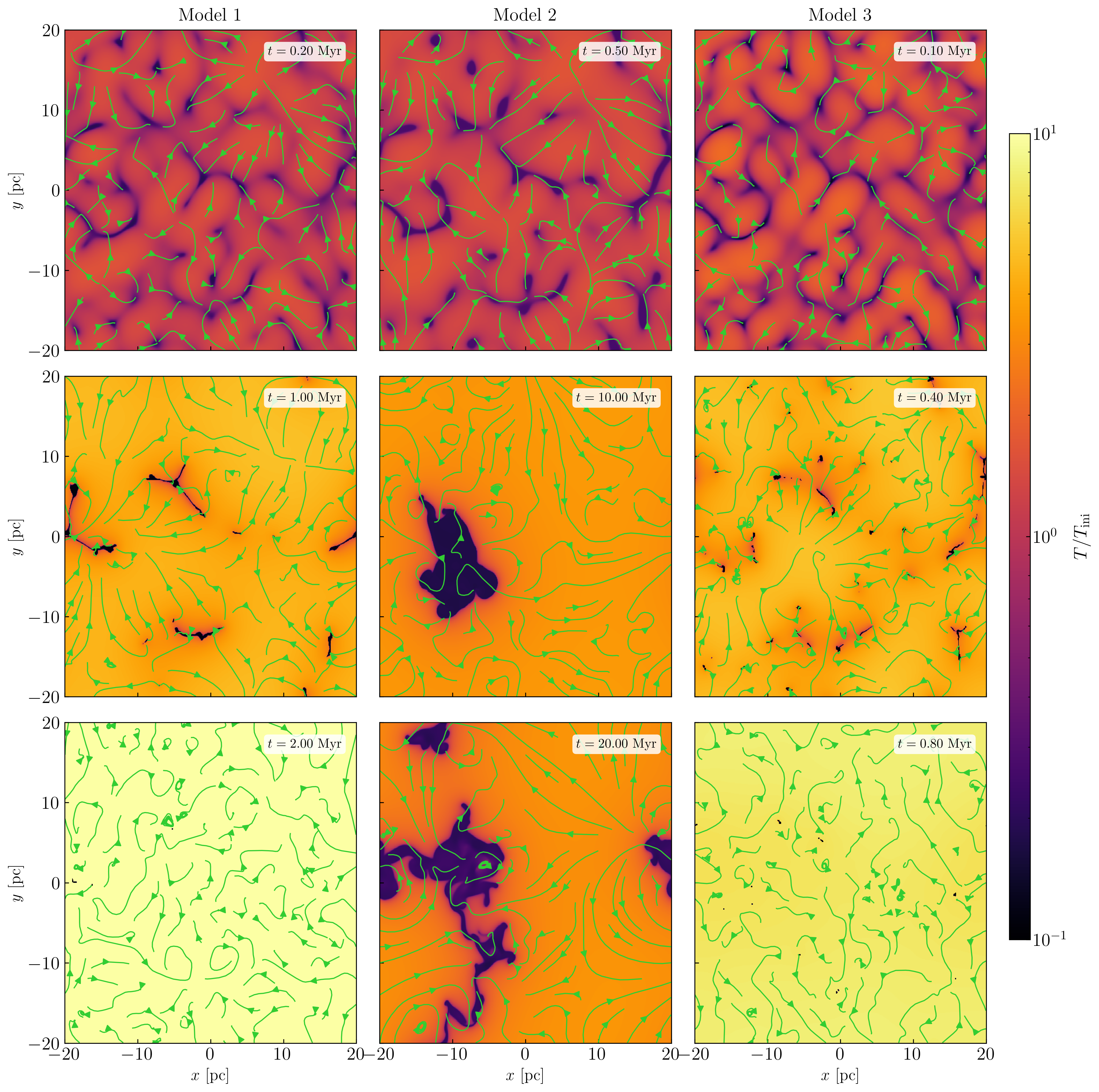}
\caption{Spatial evolution of the temperature distribution (normalized by $T_{\rm ini}$) in the $x-y$ plane for $T_{\rm ini} = 10^5\ \mathrm{K}$ across the three models: Model~1 (left panels), Model~2 (middle panels), and Model~3 (right panels).
Time advances from top to bottom.
Green streamlines represent the velocity field at each snapshot.}
\label{fig:results:T1_temperature}
\end{figure*}

In this section, we present the results of our numerical simulations for models summarized in Table \ref{tab:Heating_parameters}.
The simulations are integrated up to $t = 2\ {\rm Myr}$, with the exception of Model~2, which requires a longer integration time to reach a saturated multi-phase state.
This section is organized as follows: Section~\ref{subsec:results:evolution} describes the spatial and dynamical evolution of the gas temperature; Section~\ref{subsec:results:thermal} investigates the thermodynamic trajectories in the density--pressure phase diagram and interprets the phase transition properties using the static criterion derived in Section~\ref{sec:static}; and Section~\ref{subsec:results:mass_fraction} analyzes the temporal evolution of the mass fraction in each thermal phase.

\subsection{Dynamical Evolution}
\label{subsec:results:evolution}

\begin{figure*}
\includegraphics[width=\linewidth]{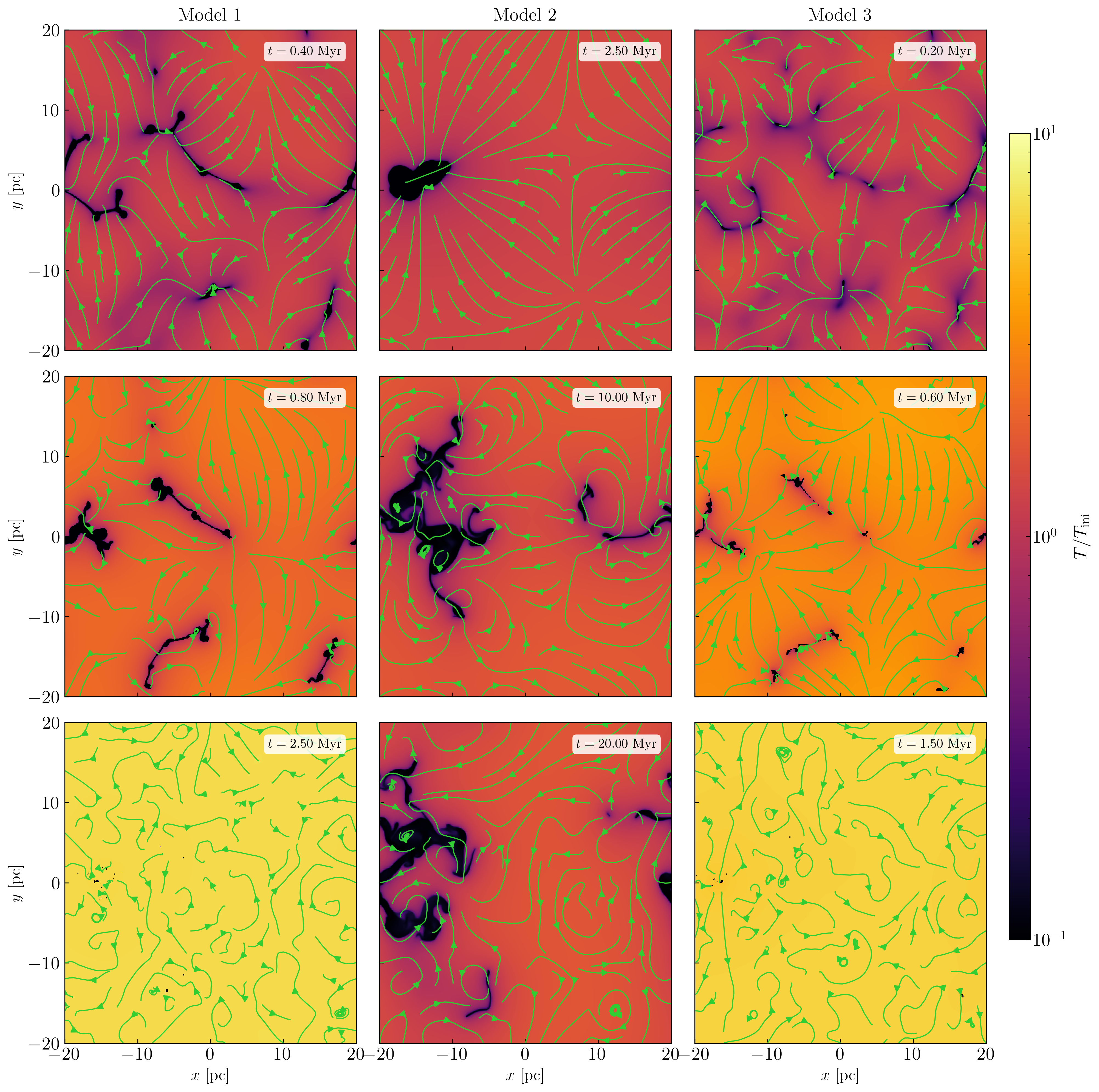}
\caption{Same as Figure~\ref{fig:results:T1_temperature}, but for an initial temperature of $T_{\rm ini} = 2 \times 10^5\ \mathrm{K}$.}
\label{fig:results:T2_temperature}
\end{figure*}

We first present the spatial evolution of the temperature field in the $x-y$ plane for each model.
Figures~\ref{fig:results:T1_temperature} and \ref{fig:results:T2_temperature} display the spatial temperature distribution for initial temperatures of $T_{\rm ini} = 10^5\ \mathrm{K}$ and $2 \times 10^5\ \mathrm{K}$, respectively.

In all models, fluctuations initially grow via thermal instability, leading to runaway cooling and condensation from the initial state into the colder phase at $T \sim 10^4\ \mathrm{K}$ (top panels).
Following this initial condensation phase, in ``mono-stable'' Models~1 (left panels) and 3 (right panels), the colder gas subsequently undergoes thermal evaporation (i.e., net mass transport from the colder phase back to the hotter phase) until all colder clouds completely vanish.
Subsequently, the resulting single hotter phase enters a higher-temperature regime out of thermal equilibrium, where further condensation is suppressed by thermal stability (in Model~1; Appendix~\ref{sec:appendix_thermal_stability}) and thermal conduction (in Model~3).
Conversely, in ``bi-stable'' Model~2 (middle panels), the system approaches a saturated multi-phase turbulent state, resembling the classical two-phase ISM \citep{Koyama_Inutsuka2006, Iwasaki_Inutsuka2014}.
This qualitative difference in evolutionary outcomes stems from the prescribed heating mechanism, which alters the stability of the equilibrium curve (Section~\ref{sec:model}) as discussed in detail in Section~\ref{subsec:results:thermal}.

Before proceeding to the detailed thermodynamic phase-space evolution, it is useful to summarize how the heating model and $T_{\rm ini}$ dictate the overall dynamics. 
First, for a given $T_{\rm ini}$, the adopted heating model fundamentally dictates the final state of the system: a ``bi-stable'' heating prescription (Model~2) allows for the long-term survival of a multi-phase medium, whereas a ``mono-stable'' prescription (Models~1 and 3) drives the system toward a single hotter phase via continuous evaporation until all colder clouds completely vanish. 
Second, while the initial temperature $T_{\rm ini}$ does not significantly alter the ultimate thermodynamic outcome, it controls the evolutionary timescale. 
For a given density, the cooling timescale at $T_{\rm ini} = 10^5\ {\rm K}$ is shorter than at $T_{\rm ini} = 2 \times 10^5\ {\rm K}$, because $t_{\rm cool} \propto T / \Lambda (T)$ and $\Lambda (10^5\ {\rm K}) > \Lambda (2 \times 10^5\ {\rm K})$ (see Figure~\ref{fig:cooling_function}), leading to more rapid thermal condensation and subsequent evaporation \citep[][]{Koyama_Inutsuka2006}.

\subsection{Evolution of the Thermodynamic State on the Phase Diagram}
\label{subsec:results:thermal}

\begin{figure*}
\includegraphics[width=\linewidth]{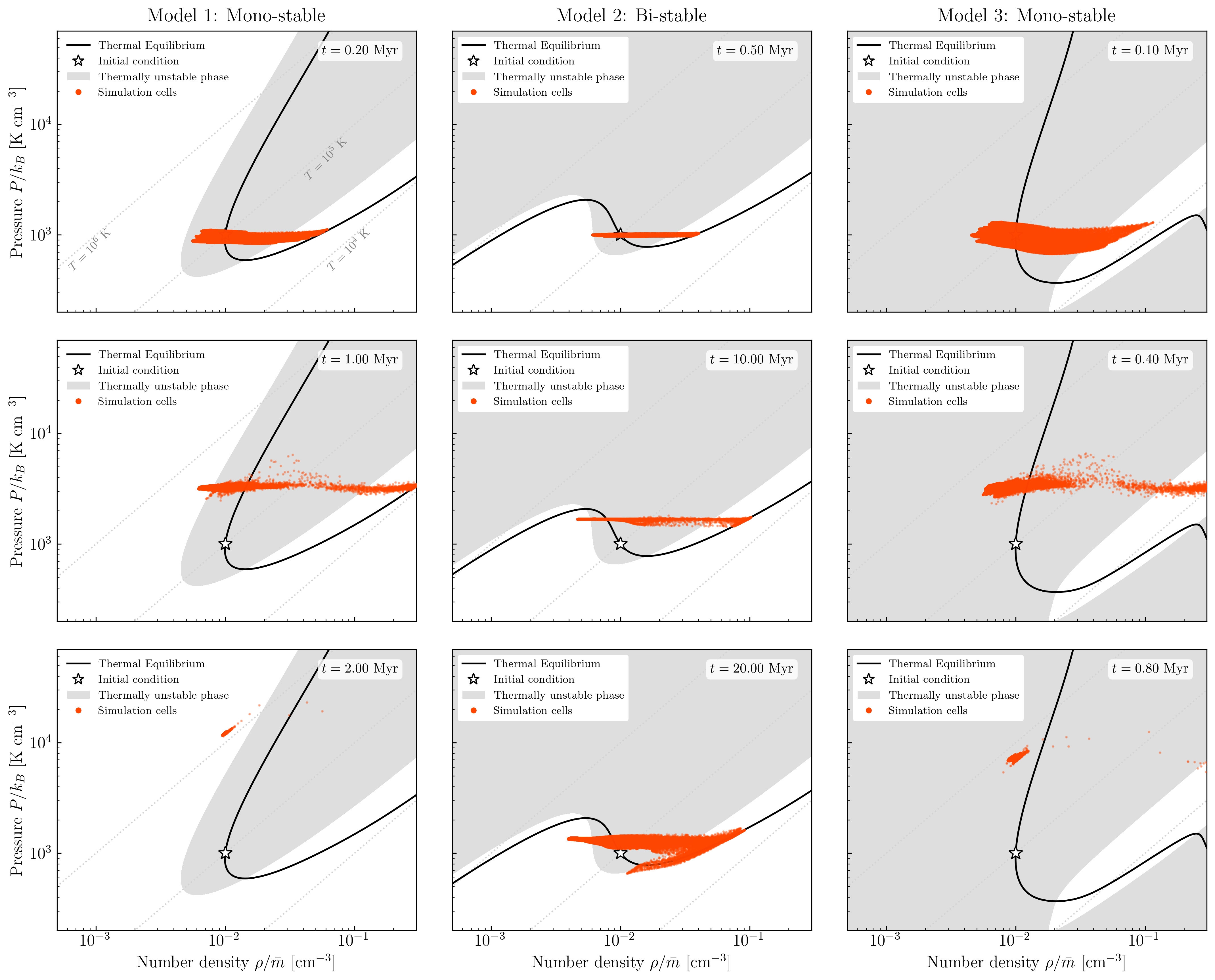}
\caption{Thermodynamic evolution in the density ($\rho/\bar{m}$)--pressure ($P/k_{\rm B}$) phase diagram for each model with $T_{\rm ini} = 10^5\ {\rm K}$.
Time proceeds from top to bottom.
Red points show the thermodynamic states of all grid cells at each snapshot, and the star symbol indicates the initial uniform state. The solid black curve represents the thermal equilibrium curve, $\mathcal{G}(\rho/\bar{m}, T) = (\rho / \bar{m})^2 \Lambda(T)$, and the shaded region highlights the thermally unstable phase defined in Appendix~\ref{sec:appendix_thermal_stability}.
Note that only Model~2 (middle panels) exhibits a ``bi-stable'' phase structure, where the equilibrium curve at higher temperatures lies within the thermally stable phase (non-shaded region). In contrast, ``mono-stable'' Models~1 (left panels) and 3 (right panels) possess only a single stable warm phase on the equilibrium curve, since their equilibrium curves at high temperatures fall entirely within the thermally unstable phase (shaded region). In Model~1, however, the high-temperature region out of thermal equilibrium (upper-left non-shaded area) is thermally stable under the extended \citet{Schwarz+1972} criterion (Appendix~\ref{sec:appendix_thermal_stability}), and the entire gas evolves toward this state.}
\label{fig:results:T1_phase}
\end{figure*}

\begin{figure*}
\includegraphics[width=\linewidth]{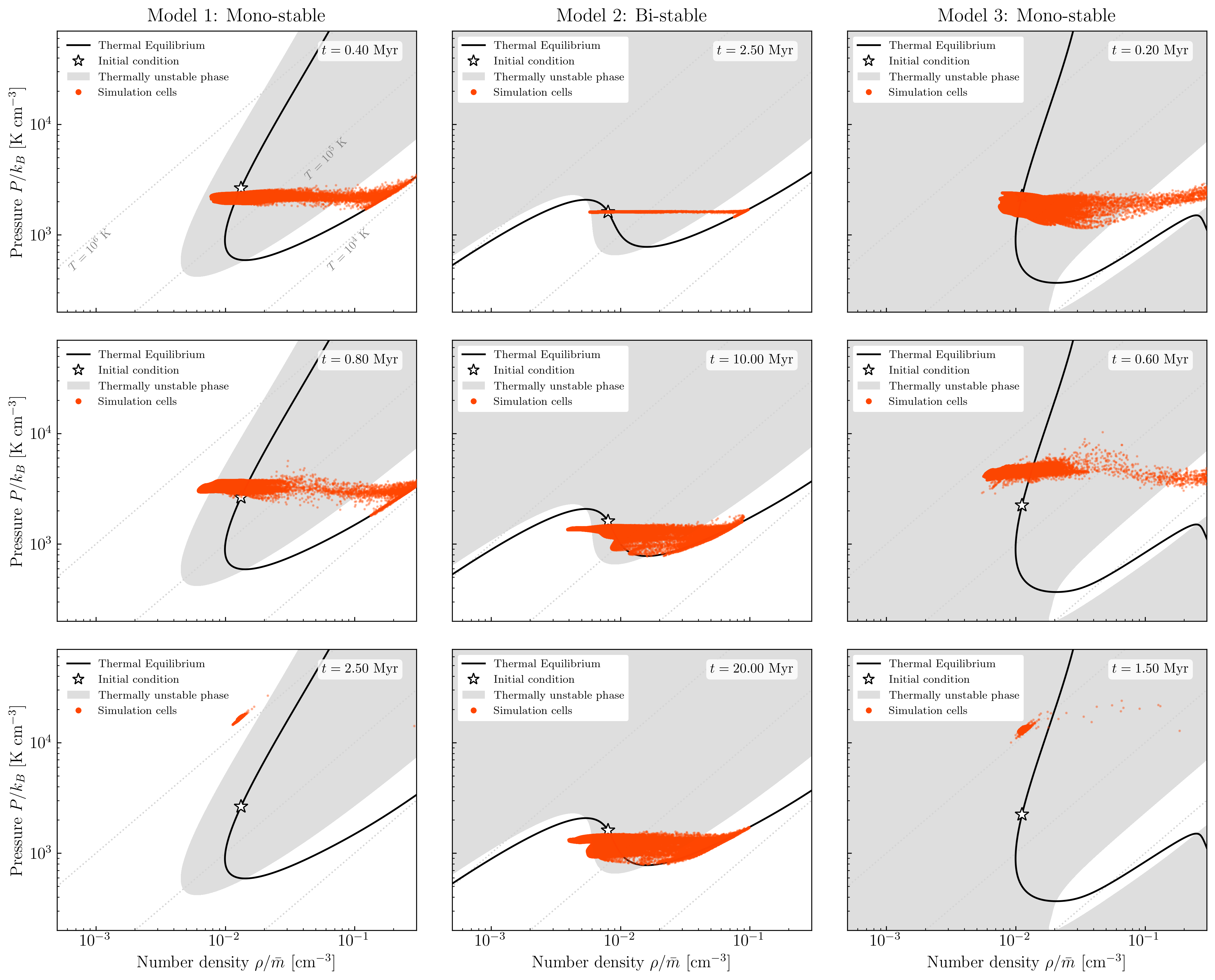}
\caption{Same as Figure~\ref{fig:results:T1_phase}, but for an initial temperature of $T_{\rm ini} = 2 \times 10^5\ {\rm K}$.}
\label{fig:results:T2_phase}
\end{figure*}

We next examine the temporal evolution of the thermodynamic state in the density--pressure ($\rho/\bar{m}$--$P$) phase diagram for each model (cf. Figure~\ref{fig:EQcurve_models}).
Figures~\ref{fig:results:T1_phase} and \ref{fig:results:T2_phase} present phase-space snapshots at various times for $T_{\rm ini} = 10^5\ {\rm K}$ and $2 \times 10^5\ {\rm K}$, respectively.
Initially, the fluctuations with $\delta \rho/\rho = 0.1$ trigger thermal instability, driving the gas to evolve quasi-isobarically into distinct hotter and colder phases.
After a few cooling timescales, the thermodynamic state reaches the thermally stable phase (indicated by the non-shaded region defined in Appendix~\ref{sec:appendix_thermal_stability}). 
Mass preferentially populates the colder phase owing to the density-squared dependence of the volumetric cooling rate, $(\rho / \bar{m})^2 \Lambda(T)$.

\subsubsection{Interpretation Using $T_{\rm stat}$}
\begin{figure*}
	\centering
	\includegraphics[width=\linewidth]{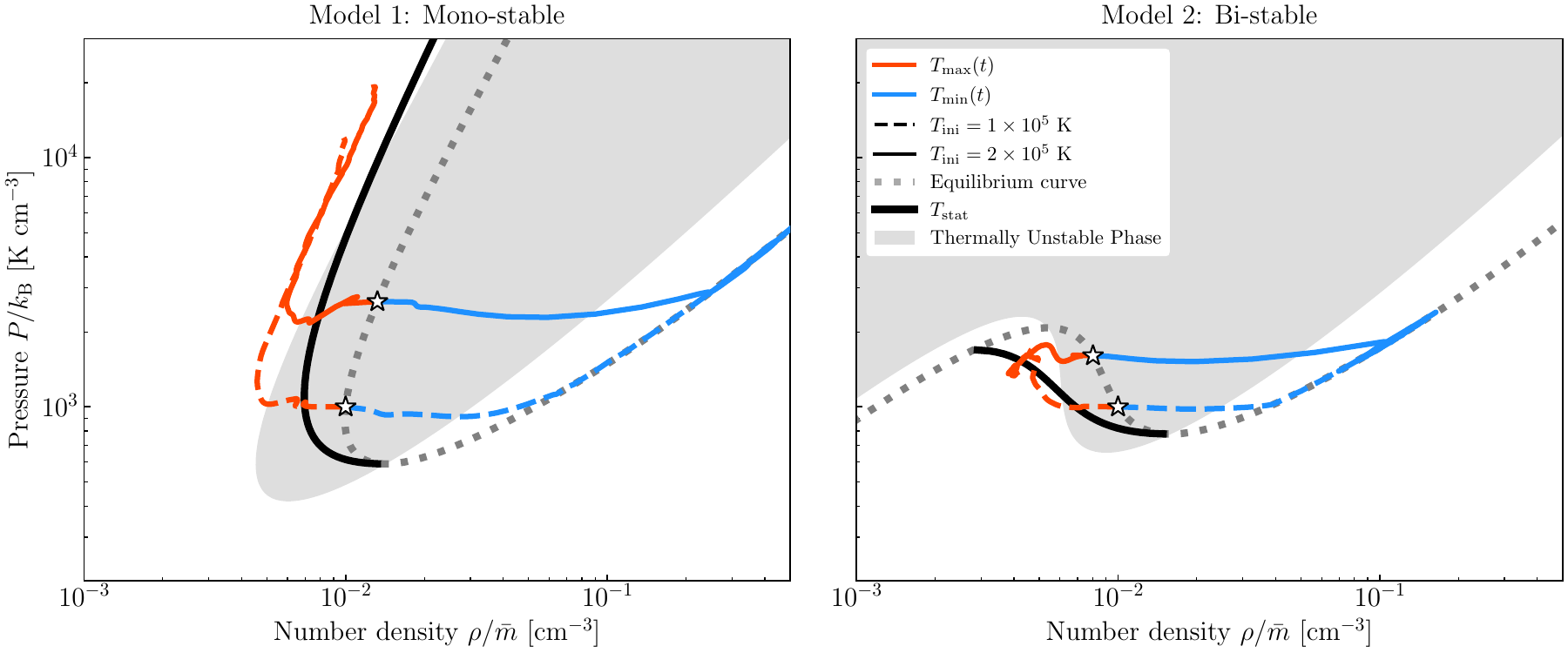}
	\caption{Evolutionary trajectories of the maximum (red) and minimum (blue) temperatures for Models~1 (left panel) and 2 (right panel).
	The colored dashed and solid lines represent trajectories for $T_{\rm ini} = 10^5\ {\rm K}$ and $2 \times 10^5\ {\rm K}$, respectively, and the star symbols correspond to the initial conditions ($\rho_{\rm ini}/\bar{m},\ P_{\rm ini}$).
	The gray dotted line represents the thermal equilibrium curve, $(\rho / \bar{m})^2 \Lambda (T) - \mathcal{G}(\rho/\bar{m},T)=0$, while the black solid line represents the quasi-static temperature $T_{\rm stat}$ smoothly connected to the equilibrium colder phase, as defined in Equation~\eqref{eq:static:static_T_stat}.
	}
	\label{fig:result:track}
\end{figure*}

To physically interpret the phase transition dynamics, we utilize the quasi-static temperature $T_{\rm stat}$ defined in Equation~\eqref{eq:static:static_T_stat}.
Figure~\ref{fig:result:track} shows the evolutionary trajectories of the maximum (red; $T_{\rm max}$) and minimum (blue; $T_{\rm min}$) temperatures in the $(\rho / \bar{m})$--$P$ phase space for Models~1 (left panel) and 2 (right panel) with $T_{\rm ini} = 10^5\ {\rm K}$ (dashed) and $2 \times 10^5\ {\rm K}$ (solid). 
Since the ``mono-stable'' Models~1 and 3 exhibit similar evolutionary trends for a given $T_{\rm ini}$, we focus primarily on Models~1 and 2.
Alongside the thermal equilibrium curve (grey dotted line), we plot $T_{\rm stat}$ as the black solid line. Here, the temperature of the corresponding equilibrium colder phase, $T_{\rm low}$, is determined by $(\rho_{\rm low} / \bar{m})^2\Lambda (T_{\rm low}) - \mathcal{G} (\rho_{\rm low} / \bar{m}, T_{\rm low}) = 0$ at an ambient pressure $P$, with $T_{\rm low} < 10^5\ {\rm K}$.

As shown in Figure~\ref{fig:result:track}, the trajectories of $T_{\rm min} (t)$ are nearly identical between Models~1 and 2: initial fluctuations grow toward the thermally stable phase (non-shaded region) and subsequently evolve along the equilibrium curve (grey dotted line) after satisfying the equilibrium condition.

In contrast, the trajectories of $T_{\rm max} (t)$ exhibit key differences between the ``mono-stable'' Model~1 and the ``bi-stable'' Model~2 even for the same $T_{\rm ini}$.
After crossing $T_{\rm stat}$, $T_{\rm max} (t)$ monotonically increases over time in Model~1, while it remains nearly constant in Model~2.
This behavior is fundamentally determined by whether $T_{\rm stat}$ intersects the thermal equilibrium curve on the phase diagram. 
In Model~1, $T_{\rm stat}$ never intersects the equilibrium curve, indicating that no saturation pressure $P_{\rm sat}$ exists.
Without $P_{\rm sat}$, no static two-phase equilibrium can be established; net heating drives $T_{\rm max}$ upward beyond $T_{\rm stat}$ and sustains cloud evaporation, i.e., $j > 0$ in Equation~\eqref{eq:static:energy_integ_T}, transitioning the system into a single-phase higher-temperature gas.
On the other hand, in Model~2, $T_{\rm stat}$ intersects the equilibrium curve at the saturation pressure $P_{\rm sat}$.
Upon reaching this temperature, the gas maintains the quasi-static balance, successfully sustaining the multi-phase structure shown in the middle panels of Figures~\ref{fig:results:T1_temperature} and \ref{fig:results:T2_temperature}.

\subsection{Mass Fraction of Each Phase}
\label{subsec:results:mass_fraction}
\begin{figure*}
	\centering
	\includegraphics[width=\linewidth]{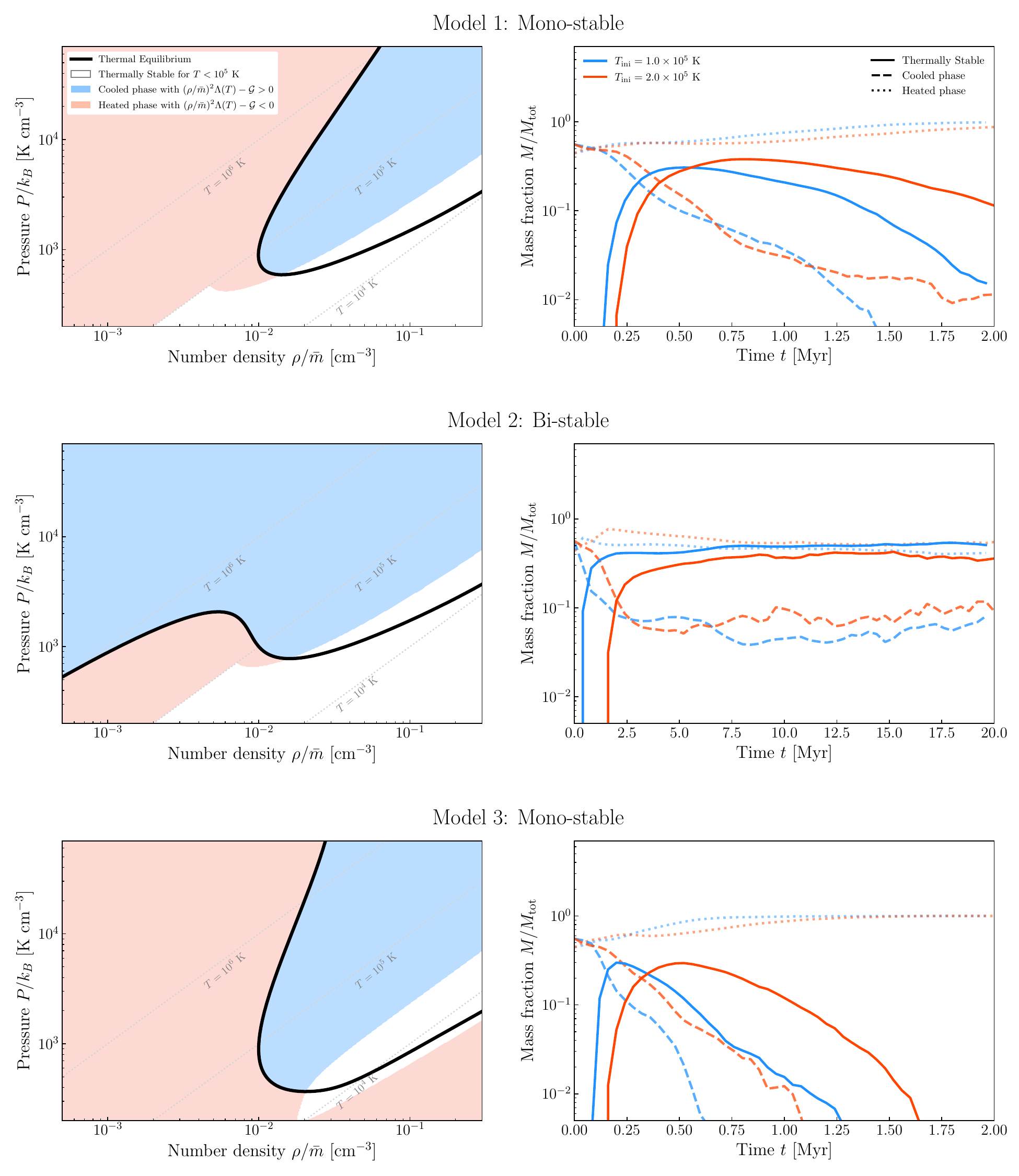}
	\caption{Time evolution of the mass fraction in each phase for the three models.
	The left panels illustrate the definition of each phase on the phase diagram: the non-shaded area represents the thermally stable (colder) phase ($T < 10^5\ {\rm K}$; Appendix~\ref{sec:appendix_thermal_stability}); the blue-shaded area corresponds to the net-cooling (cooled) phase, where $(\rho / \bar{m})^2 \Lambda(T) - \mathcal{G}(\rho/\bar{m}, T) > 0$; the red-shaded area indicates the net-heating (heated) phase, where $(\rho / \bar{m})^2 \Lambda(T) - \mathcal{G}(\rho/\bar{m}, T) < 0$.
	The results for $T_{\rm ini} = 10^5\ \mathrm{K}$ and $2 \times 10^5\ \mathrm{K}$ are plotted in blue and red, respectively. 
	Solid lines show the mass fraction of the thermally stable (non-shaded) phase, dashed lines represent the cooled (blue-shaded) phase, and dotted lines correspond to the heated (red-shaded) phase.}
	\label{fig:results:mass_fraction}
\end{figure*}

In this subsection, we examine the phase transition dynamics in terms of the mass fraction in each thermal phase for each model.
To evaluate the mass fractions, we classify the gas thermodynamic states into three distinct phases, as illustrated in the left panels of Figure~\ref{fig:results:mass_fraction}.
The non-shaded region represents the thermally stable (colder) phase, which does not satisfy the instability condition in Equation~\eqref{eq:append:unstable}. 
The shaded regions represent the remaining phases undergoing either net cooling or net heating. 
Specifically, the blue-shaded region corresponds to net cooling, and the red-shaded region corresponds to net heating.
We summarize this phase classification as follows:
\begin{itemize}
	\item Thermally stable (colder) phase (non-shaded area in the left panels of Figure~\ref{fig:results:mass_fraction}): defined in Section~\ref{subsec:results:thermal} (and detailed in Appendix~\ref{sec:appendix_thermal_stability}) by the stability condition with $T < 10^5\ {\rm K}$;
	\item Cooled phase (blue-shaded area in the left panels of Figure~\ref{fig:results:mass_fraction}): the remaining state dominated by net cooling, i.e., $(\rho / \bar{m})^2 \Lambda(T) - \mathcal{G}(\rho/\bar{m}, T) > 0$;
	\item Heated phase (red-shaded area in the left panels of Figure~\ref{fig:results:mass_fraction}): the remaining state dominated by net heating, i.e., $(\rho / \bar{m})^2 \Lambda(T) - \mathcal{G}(\rho/\bar{m}, T) < 0$.
\end{itemize}

The right panels of Figure~\ref{fig:results:mass_fraction} present the corresponding temporal evolution of the mass fraction in each phase for initial temperatures of $T_{\rm ini} = 10^5\ {\rm K}$ and $2 \times 10^5\ {\rm K}$.
Here, the mass fraction for each phase is calculated as $M_{\rm s} / M_{\rm tot}$. The subscript ``s'' denotes the specific phase (i.e., stable, cooled, or heated), $M_{\rm s}$ is the mass of that phase, and $M_{\rm tot}$ is the total mass within the computational domain, defined as \citep[cf.][]{Iwasaki_Inutsuka2014}:
\begin{align}
    M_{\rm s} = \int_{V_{\rm s}}\rho\,dV,\quad
	M_{\rm tot} = \int_{V_{\rm tot}}\rho\,dV,
\end{align}
where $V_{\rm s}$ indicates the volume occupied by phase ``s'', and $V_{\rm tot}$ is the total volume of the domain.
While the overall trends are qualitatively similar between the $T_{\rm ini} = 10^5\ {\rm K}$ and $2 \times 10^5\ {\rm K}$ cases, the $T_{\rm ini} = 2 \times 10^5\ {\rm K}$ case exhibits a slower evolution (i.e., prolonged condensation and evaporation) compared to the $T_{\rm ini} = 10^5\ {\rm K}$ case. 
This is a direct consequence of the longer cooling timescale at higher $T_{\rm ini}$ (see Section~\ref{subsec:results:thermal} for details).

Consistent with the thermodynamic evolution discussed in Sections~\ref{subsec:results:evolution} and \ref{subsec:results:thermal}, the ``mono-stable'' Models~1 and 3 exhibit significantly different behaviors compared to the ``bi-stable'' Model~2.
In Models~1 and 3, the mass fraction of the stable (colder) phase initially increases during the primary condensation phase, but subsequently decreases during the evaporation phase.
As noted in Section~\ref{subsec:results:evolution}, all colder clouds eventually evaporate in these models, causing $M_{\rm stable} / M_{\rm tot}$ to decline to zero in the long-term evolution.
Conversely, in Model~2, the mass fraction of the stable phase increases during condensation and subsequently saturates at a nearly constant value of $M_{\rm stable} / M_{\rm tot} \simeq 0.5$. This behavior is consistent with previous studies of thermal instability in the diffuse ISM \citep[e.g.,][]{Koyama_Inutsuka2006, Iwasaki_Inutsuka2014}.

\section{Conditions for Sustaining a Multi-Phase Galactic Halo}
\label{sec:discuss:survival}

In Section~\ref{sec:results}, we demonstrate that the phase structure of the Galactic halo is governed by whether the quasi-static temperature $T_{\rm stat}$ intersects the thermal equilibrium curve, yielding a saturation pressure $P_{\rm sat}$. 
While our idealized hydrodynamic simulations show that continuous, efficient heating in the hot phase eliminates $P_{\rm sat}$ and drives the system toward a single-phase higher-temperature gas, colder clouds are observed in the realistic Galactic halo. 
To understand the physical conditions that allow multi-phase halo gas to persist, we must look beyond our simplified framework. 
In this section, we discuss two crucial mechanisms omitted from our calculations that regulate cloud evaporation: the temporal variability of heating sources (Section~\ref{subsec:discuss:heating}) and anisotropic thermal conduction mediated by magnetic fields (Section~\ref{subsec:discuss:bfield}), and then discuss how our static model applies to dynamical halo environments and global simulations (Section~\ref{subsec:discuss:global}).

\subsection{Temporal Variability of Heating Sources}
\label{subsec:discuss:heating}

Our numerical simulations parameterize the heating rate $\mathcal{G}(\rho/\bar{m}, T)$ to capture characteristic dependencies on density and temperature. 
In particular, Model~3 ($\mathcal{G} \propto \rho^{-0.5}$) was designed to capture the physics of cosmic-ray (CR) heating in the diffuse Galactic halo. 
Microphysically, streaming CRs excite resonant Alfv\'en waves via the streaming instability \citep[e.g.,][]{Kulsrud2005,Thomas_Pfrommer2019, Shimoda_Inutsuka2022, Habegger_Zweibel_2024}; these waves subsequently damp and transfer energy to the thermal background plasma \citep[e.g., ][]{Lee_Volk1973, Achterberg1981}, heating lower-density gas with high efficiency ($\mathcal{G}/\rho \propto \rho^{-1.5}$, assuming constant CR pressure gradient and magnetic field strength). 
Operating this mechanism as an efficient heating source requires both an adequate supply of CRs (typically injected via galactic winds driven by supernova explosions) and ambient magnetic fields to support Alfv\'en wave propagation and dissipation.

In our simulations, we assumed the heating normalization to be temporally steady and spatially uniform (i.e., $\mathcal{G}_0 = \mathrm{const}$). 
Under such persistent heating, the mono-stable Models~1 and 3 lack a saturation pressure $P_{\rm sat}$ and evolve toward a higher-temperature regime out of thermal equilibrium, causing colder clouds to completely evaporate (Section~\ref{subsec:results:evolution}). 
In the actual Galactic halo, however, colder H\,{\sc i} clouds are ubiquitous and are considered crucial reservoirs for fueling star formation in the Galactic disk \citep[e.g.,][]{Richter+2017, Seno+2026b}. 
If such efficient heating operated continuously throughout the halo, these clouds would be eradicated long before accreting onto the disk.

This discrepancy is naturally resolved by the temporal variability of halo heating. 
Since cosmic-ray injection and galactic feedback (e.g., from supernovae and stellar winds) are intrinsically episodic, energy input into the halo is bursty and non-stationary. 
During feedback outbursts, strong heating can temporarily drive ambient temperatures above $T_{\rm stat}$, initiating cloud evaporation. 
Conversely, during quiescent intervals, diminished heating shifts the halo into a cooling-dominant regime, allowing colder clouds to halt evaporation, grow via re-condensation, and survive to accrete onto the Galactic disk.

Furthermore, heating via CR-driven Alfv\'en wave damping inherently requires ambient magnetic fields, which are omitted in our hydrodynamic calculations. 
This highlights the second crucial factor for halo cloud survival: the direct impact of magnetic fields on thermal transport.

\subsection{Anisotropic Thermal Conduction by Magnetic Fields}
\label{subsec:discuss:bfield}

Beyond mediating Alfv\'en wave-damping heating, magnetic fields fundamentally alter the conductive heat flux that underpins $T_{\rm stat}$. 
In the high-$\beta$ plasma of the Galactic halo ($\beta \equiv P_{\rm th} / P_{\rm mag} \sim 10$), magnetic tension plays a subordinate dynamical role; instead, the primary impact of magnetic fields arises from the severe anisotropy they impose on thermal conduction. 
Because electrons gyrate tightly along magnetic field lines, cross-field conduction is governed by \citep{Braginskii1965}:
$
    \kappa_{\perp} = \kappa_{\parallel} / \left [ 1 + (\omega_{\rm c} \tau_{\rm ep})^2 \right ]\,
$
where $\omega_{\rm c} = eB / (m_{\rm e}c)$ is the electron cyclotron frequency, $\tau_{\rm ep}$ is the electron-ion collision time, and $\kappa_{\parallel}$ is the classical Spitzer conductivity parallel to the magnetic field \citep{Spitzer2006}. 
For typical halo conditions ($B \sim 1\ \mu{\rm G}$, $n \sim 10^{-3}\ {\rm cm}^{-3}$, and $T \sim 10^6\ {\rm K}$), the electron Hall parameter is extraordinarily large, $\omega_{\rm c} \tau_{\rm ep} \sim 10^{11}$, rendering cross-field conduction virtually non-existent ($\kappa_{\perp} / \kappa_{\parallel} \sim 10^{-22}$).

While our analytical criterion and hydrodynamic simulations assume isotropic conduction ($\kappa = \kappa_{\parallel}$), realistic halo clouds often become magnetically insulated. 
As warm clouds condense and move relative to the ambient medium, magnetic field lines are naturally draped parallel to the cloud interface. 
This alignment effectively quenches the conductive heat flux from the surrounding hot halo into the warm phase, suppressing cloud evaporation even when the ambient temperature exceeds $T_{\rm stat}$. 
Consequently, anisotropic thermal conduction can significantly broaden the conditions under which a multi-phase medium persists. 
Self-consistently quantifying this suppression and the resulting phase equilibrium requires magnetohydrodynamic (MHD) simulations, which we leave to our ongoing Paper~II.


\subsection{Applicability to Dynamical Environments and Global Simulations}
\label{subsec:discuss:global}

In many simulated galaxies, starburst or AGN winds, satellite flybys, and mergers drive strong flows, turbulence, and time-varying heating and cooling in the circumgalactic medium (CGM) \citep[e.g.,][]{FaucherGiguere_Oh_2023, Yang+2026, Biba_Nelson2026}.
These motions may break our global static assumption, so our model applies more directly in relatively quiet galaxies like the Milky Way.
Even in turbulent gas, our $T_{\rm stat}$ picture might potentially apply in a local rest frame where pressure stays nearly constant across the thin interface, which we will test in future work.
Global CGM precipitation models \citep[e.g.,][]{Voit2015a, Voit+2015b, Voit+2015c, Voit+2017, Voit2019, Voit2021} and galaxy- or cosmological-scale simulations \citep[e.g.,][]{Yang+2026, Biba_Nelson2026} capture large-scale dynamics, but due to limited spatial resolution, they cannot resolve the sub-parsec Field length ($\lambda_{\rm F}$; Appendix~\ref{sec:appendix_resolution}); therefore, $T_{\rm stat}$ may provide a conveient measure for unresolved transition layers.

As a caveat, the dominant heating changes with cosmic epoch.
At high redshift, denser gas and strong UV or photoelectric heating with a high-temperature cutoff (Model~2) maintain $P_{\rm sat}$ and support multi-phase gas, whereas at low redshift, cosmic-ray heating (Model~3) dominates in diffuse halos, removing $P_{\rm sat}$ and promoting evaporation.

\section{Conclusion}
\label{sec:conclusion}

In this paper, we have investigated the non-linear evolution of thermal instability and phase transition dynamics in the Galactic halo. 
By integrating the one-dimensional steady-state energy equation with radiative cooling, parameterized heating, and thermal conduction, we introduced a novel analytical criterion: the quasi-static temperature $T_{\rm stat}$. 
We demonstrated that whether $T_{\rm stat}$ intersects the thermal equilibrium curve, yielding a saturation pressure $P_{\rm sat}$, serves as the fundamental condition dictating whether the system sustains a multi-phase medium or transitions into a single-phase hot medium.

We verified this theoretical criterion using two-dimensional high-resolution hydrodynamic simulations across various parameterized heating models and initial temperatures. 
In models where heating remains efficient at high temperatures (the ``mono-stable'' Models~1 and 3), $T_{\rm stat}$ does not intersect the thermal equilibrium curve and thus no $P_{\rm sat}$ exists, preventing a two-phase equilibrium and driving the entire system toward a single-phase hot gas as colder clouds evaporate.
Conversely, when heating efficiency declines at high temperatures (the ``bi-stable'' Model~2), $T_{\rm stat}$ intersects the equilibrium curve at $P_{\rm sat}$, enabling the multi-phase structure to be sustained.
In this way, the fate of multi-phase structure of the galactic halo is determined by the temperature dependence of the heating mechanisms. 

Future studies should incorporate several key processes discussed in Section~\ref{sec:discuss:survival} to extend our framework to realistic halo environments. 
First, in our ongoing Paper~II, we will use magnetohydrodynamic (MHD) simulations to examine how anisotropic conduction ($\kappa_{\perp} \ll \kappa_{\parallel}$) magnetically insulates colder clouds, enabling their survival even above $T_{\rm stat}$. 
Second, episodic energy injection (e.g., supernova and cosmic-ray feedback) is essential to evaluate cloud survival during cooling-dominant intervals. 
Finally, incorporating non-equilibrium ionization will bridge theoretical phase transitions with circumgalactic absorption observations \citep[e.g.,][]{Tumlinson+2011, Tumlinson+2013}.

\section*{Acknowledgements}

We are grateful to the referee, Dr. Curtis Struck, for his kind and dedicated comments, which significantly improved this manuscript.
Numerical simulations in this paper were conducted by the Cray XD2000 (Aterui III) at the Center for Computational Astrophysics of National Astronomical Observatory of Japan. 
This work was supported in part by JSPS KAKENHI grant Nos. 24KJ1302 (I.S.) and JP25H00394 (S.I. and J.S.). 
The software used in this paper is Athena++ \citep{Stone+2020}.

\section*{Data Availability}

The data underlying this article will be shared on reasonable request to the corresponding author.



\bibliographystyle{mnras}
\bibliography{example} 




\appendix

\section{Resolution Dependence of Cloud Evaporation}
\label{sec:appendix_resolution}

In Section~\ref{sec:model}, we emphasized that resolving the Field length $\lambda_{\rm F}$ in Equation~\eqref{eq:Field_length} is essential to prevent artificial numerical suppression of thermal conduction and to accurately capture the non-linear development of thermal instability \citep[e.g.,][]{Koyama_Inutsuka2004}. 
In this appendix, we examine the numerical convergence of our simulations by testing the dependence of the phase transition dynamics on spatial grid resolution. 
Specifically, we consider Model~1 ($\mathcal{G} \propto \rho / \bar{m}$) with $T_{\rm ini} = 10^5\ {\rm K}$, where colder clouds undergo complete evaporation in our fiducial run, and evaluate the temporal evolution of the mass fraction of the thermally stable colder phase (defined in Section~\ref{subsec:results:mass_fraction}) across four different grid resolutions: $N = 64^2$, $128^2$, $256^2$, and $512^2$. 
These choices correspond to resolving the Field length ($\lambda_{\rm F} \simeq 0.65\ {\rm pc}$) with approximately $1$, $2$, $4$, and $8$ grid cells, respectively.

\begin{figure}
	\centering
	\includegraphics[width=\linewidth]{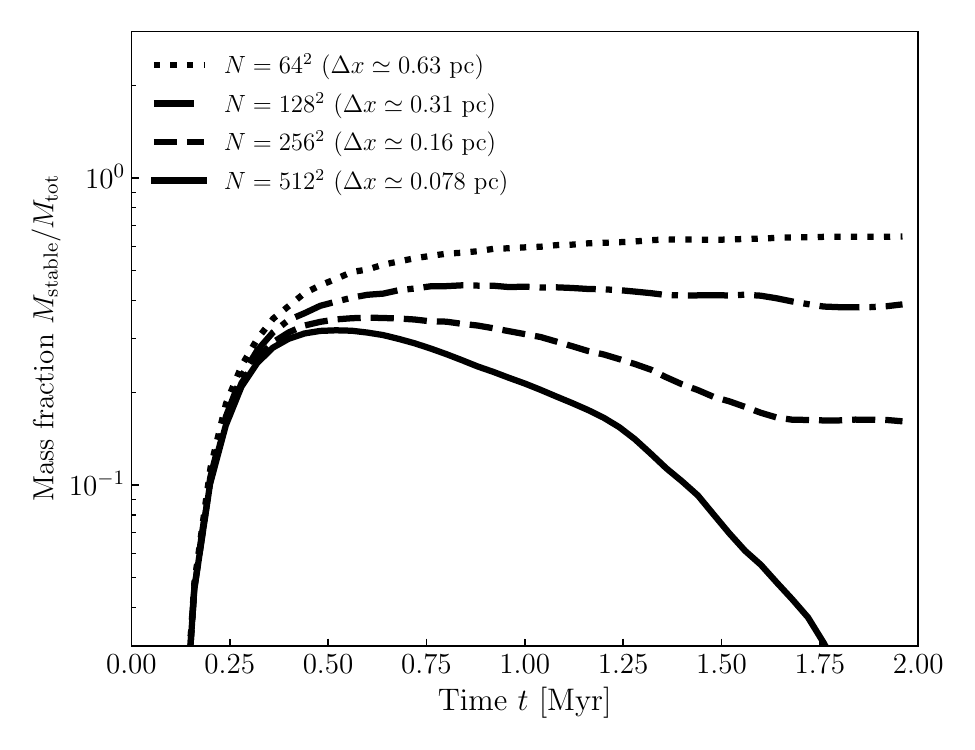}
	\caption{Spatial resolution dependence of the mass fraction of the stable colder phase (defined in Section~\ref{subsec:results:mass_fraction}) for Model~1 with $T_{\rm ini} = 10^5\ {\rm K}$. The grid resolutions $N = 64^2$, $128^2$, $256^2$, and $512^2$ correspond to resolving the Field length $\lambda_{\rm F}$ with approximately $1$, $2$, $4$, and $8$ grid cells, respectively.}
	\label{fig:discuss:resolution}
\end{figure}

Figure~\ref{fig:discuss:resolution} shows the time evolution of the mass fraction of the thermally stable colder phase ($M_{\rm stable} / M_{\rm tot}$) for each resolution. 
In the runs with insufficient resolution ($N \le 256^2$), the colder gas mass fraction artificially plateaus at late times, yielding a significantly larger fraction than the high-resolution run. 
In particular, the run with $N = 256^2$ (resolving $\lambda_{\rm F}$ with only $\approx 4$ grid cells) fails to capture continuous evaporation and prematurely converges to an artificial constant mass fraction, i.e., $M_{\rm stable} / M_{\rm tot} \simeq 0.2$. 
This numerical artifact arises because the insufficiently resolved cloud-ambient interface artificially broadens the contact discontinuity, effectively lengthening the thermal conduction timescale ($\tau_{\rm cond} \propto \Delta x^2 / \kappa$) and suppressing heat transport into the cloud.

In contrast, when $\lambda_{\rm F}$ is resolved by at least $\approx 8$ grid cells ($N = 512^2$, $\Delta x \simeq 7.8 \times 10^{-2}\ {\rm pc}$), thermal conduction across the interface is properly captured. 
The mass fraction continues to decline monotonically, demonstrating complete cloud evaporation. 
This convergence test demonstrates that at least $\approx 8$ grid cells per $\lambda_{\rm F}$ are required to reliably follow conductive cloud evaporation. 
Consequently, numerical simulations with insufficient spatial resolution risk artificially prolonging the survival times of colder clouds in hot halo environments, which would lead to an overestimation of the cold gas accretion rate onto galactic disks.

\section{Definition of Thermally Unstable Phases with a Heating Source}
\label{sec:appendix_thermal_stability}
In this appendix, we derive the criterion used to determine the thermally unstable phases presented in Section~\ref{subsec:results:thermal}.

\citet{Schwarz+1972} analyzed thermal instability under conditions where the background medium undergoes isochoric cooling. However, their analysis did not explicitly include a heating source, $\mathcal{G}(\rho, T)$, which is incorporated in our model. We therefore extend their formulation by including an explicit heating term.

For simplicity, we consider a one-dimensional system governed by the following energy equation:
\begin{align}
	\dfrac{1}{\gamma - 1}\frac{dP}{dt} + \dfrac{\gamma}{\gamma - 1}\frac{P}{\rho}\frac{d\rho}{dt} = -\mathcal{L} + \mathcal{G} + \frac{\partial}{\partial x} \left( \kappa \frac{\partial T}{\partial x} \right),
	\label{eq:append:energy}
\end{align}
where $\mathcal{L} = \mathcal{L}(\rho, T)$ and $\mathcal{G} = \mathcal{G}(\rho, T)$ represent the volumetric cooling and heating rates, respectively.

\subsection{Unperturbed Background State}
\label{subsec:app:unperturbed}

Following \citet{Schwarz+1972}, we consider a spatially uniform background medium undergoing time-dependent cooling (or heating) with $\mathcal{L} - \mathcal{G} \neq 0$, extending the static thermal equilibrium assumption ($\mathcal{L} - \mathcal{G} = 0$) of \citet{Field1965}.
Assuming isochoric evolution, the unperturbed state is given by:
\begin{align}
	\rho &= \rho_0 = \mathrm{const.}, \\
	v    &= v_0 = 0, \\
	P    &= P_0(t), \\
	T    &= T_0(t).
\end{align}
Substituting these conditions into Equation~\eqref{eq:append:energy}, the time evolution of the background state is governed by:
\begin{align}
	\dfrac{1}{\gamma - 1}\frac{dP_0}{dt} = -\mathcal{L}(\rho_0, T_0) + \mathcal{G}(\rho_0, T_0).
	\label{eq:append:background:evolution}
\end{align}
When $\mathcal{L} - \mathcal{G} = 0$, $P_0$ and $T_0$ remain constant over time, meaning that the background is in thermal equilibrium. This corresponds directly to the original condition analyzed by \citet{Field1965}.

\subsection{Derivation of the Thermal Instability Criterion}
\label{subsec:app:perturbed}

Linearizing the governing equations around the time-evolving background with perturbations of the form $f(t, x) = f_0(t) + \delta f(t) \exp(i k x)$, we obtain the evolution equation for the perturbations:
\begin{align}
	\begin{aligned}
	&\dfrac{1}{\gamma-1}\frac{d\delta P}{dt} - \dfrac{\gamma}{\gamma-1}\dfrac{P_0}{\rho_0} \frac{d\delta \rho}{dt} \\[1mm]
	&= -(\mathcal{L}_\rho - \mathcal{G}_\rho) \delta \rho - (\mathcal{L}_T - \mathcal{G}_T) \delta T,
	\end{aligned}
\end{align}
where thermal conduction has been omitted to isolate the local instability criterion. Here, partial derivatives are defined as $\mathcal{L}_\rho \equiv (\partial \mathcal{L} / \partial \rho)_T$, $\mathcal{L}_T \equiv (\partial \mathcal{L} / \partial T)_\rho$, $\mathcal{G}_\rho \equiv (\partial \mathcal{G} / \partial \rho)_T$, and $\mathcal{G}_T \equiv (\partial \mathcal{G} / \partial T)_\rho$.

We focus on the condensation mode \citep{Field1965}, in which density perturbations grow in pressure equilibrium with their surroundings ($\delta P = 0$). Setting $\delta P = 0$, the linearized equations yield the relative density perturbation growth rate:
\begin{align}
	\dfrac{1}{\delta \tilde{\rho}}\frac{d\delta \tilde{\rho}}{dt} = \dfrac{1}{\gamma \tau_{\mathrm{cool}}}
	\left[
	s_\rho - s_T 
	- \dfrac{\rho_0 \mathcal{G}_\rho}{\mathcal{L}} 
	+ \dfrac{T_0 \mathcal{G}_T}{\mathcal{L}}
	\right],
	\label{eq:append:density_evolution}
\end{align}
where $\delta \tilde{\rho} \equiv \delta \rho / \rho_0$, $s_\rho \equiv \partial \ln \mathcal{L} / \partial \ln \rho$ and $s_T \equiv \partial \ln \mathcal{L} / \partial \ln T$ are the logarithmic slopes of the cooling function, and $\tau_{\mathrm{cool}} \equiv P_0 / [(\gamma - 1)\mathcal{L}(\rho_0, T_0)]$ is the characteristic cooling timescale of the background medium.

Thermal instability occurs when the right-hand side of Equation~\eqref{eq:append:density_evolution} is positive, causing density fluctuations to grow exponentially over time. The instability criterion is therefore expressed as:
\begin{align}
	s_\rho - s_T 
	- \dfrac{\rho_0 \mathcal{G}_\rho}{\mathcal{L}} 
	+ \dfrac{T_0 \mathcal{G}_T}{\mathcal{L}} > 0.
	\label{eq:append:unstable}
\end{align} 
In the special case without heating ($\mathcal{G} = 0$) and assuming optically thin radiative cooling with $\mathcal{L} = (\rho / \bar{m})^2 \Lambda(T)$ (giving $s_\rho = 2$), Equation~\eqref{eq:append:unstable} reduces to the classical criterion $2 - s_T > 0$ derived by \citet{Schwarz+1972}. 
Additionally, in the typical ISM case, i.e., $\mathcal{G} = (\rho/\bar{m})\Gamma$, where $\Gamma = \mathrm{const.}$ in thermal equilibrium, this criterion reduces to $1 - s_T > 0$, which is equivalent to the Field criterion \citep{Field1965}.
Using Equation~\eqref{eq:append:unstable}, we determine the thermally stable and unstable phases in Section~\ref{subsec:results:thermal}.

Equation~\eqref{eq:append:unstable} also explains why the stability of the heating-dominated higher-temperature regime ($\mathcal{G} \gg \mathcal{L}$; Figures~\ref{fig:results:T1_phase} and \ref{fig:results:T2_phase}) depends directly on the heating model.
When $\mathcal{G} \gg \mathcal{L}$, the heating terms ($-\rho_0 \mathcal{G}_\rho / \mathcal{L} + T_0 \mathcal{G}_T / \mathcal{L}$) dominate over the cooling terms ($s_\rho - s_T$).
For Model~1 ($\mathcal{G} \propto \rho$), the heating term becomes $-\mathcal{G} / \mathcal{L} < 0$, making this regime thermally stable (left panels of Figures~\ref{fig:results:T1_phase} and \ref{fig:results:T2_phase}). When a gas element expands, its density drops and its volumetric heating rate decreases relative to the surroundings, so the perturbation decays back toward the background state.
Conversely, for Model~3 ($\mathcal{G} \propto \rho^{-0.5}$), this term becomes $+0.5\,\mathcal{G} / \mathcal{L} > 0$, making this regime thermally unstable (right panels of Figures~\ref{fig:results:T1_phase} and \ref{fig:results:T2_phase}). When a gas element expands, its volumetric heating rate increases, driving further heating and expansion, although thermal conduction stabilizes the hotter phase on our simulation scales once the clouds evaporate.


\bsp	
\label{lastpage}
\end{document}